\documentclass[12pt]{iopart}

\usepackage{iopams}
\usepackage{graphicx}
\usepackage{color}

\begin{document}

\title[Oblique Whistlers]{The obliquely propagating electromagnetic drift instability at perpendicular subcritical shocks}

\author{M. E. Dieckmann\footnote{Author to whom any correspondence should be addressed.}}
\address{Dept. of Science and Technology (ITN), Link\"oping University, Campus Norrk\"oping, SE-60174 Norrk\"oping, Sweden.}
\ead{mark.e.dieckmann@liu.se}

\vspace{10pt}
\begin{indented}
\item[]August 2025
\end{indented}

\begin{abstract}
We investigate with particle-in-cell simulations and solutions of the linear dispersion relation the growth of waves in the transition layer of subcritical perpendicular fast magnetosonic shocks in collisionless plasma. The relative drift of magnetized electrons and unmagnetized ions enables a reactive coupling of oblique whistler waves and ion-acoustic waves, giving rise to unstable hybrid waves. Exponential growth rates obtained from one-dimensional simulations of spatially uniform plasma agree well with those predicted by linear theory. Two-dimensional simulations of shocks in plasma with an electron thermal-to-magnetic pressure ratio of 0.06 show no evidence of hybrid wave growth for either a reduced or the physical proton-to-electron mass ratio. Increasing the plasma temperatures by an order of magnitude facilitates electron drift speeds with larger Alfvénic Mach numbers, which accelerates the growth of the hybrid waves. These waves grow in the density overshoot of the shock, propagate along the shock boundary, and excite waves that propagate away from the shock transition layer. Their exponential growth rate in one simulation is comparable to that predicted by linear theory, while simulations of faster shocks reveal non-exponential wave growth. The wave growth persists with increasing statistical resolution of the plasma. Our results demonstrate that subcritical perpendicular shocks can be rippled by an instability similar to the modified two-stream instability and the oblique electromagnetic drift instability. The larger electron thermal-to-magnetic pressure ratios attainable at supercritical shocks may contribute to their stronger rippling.
\end{abstract}

\vspace{2pc}

% Uncomment for Submitted to journal-title message
\submitto{\PS}
\maketitle

\section{Introduction}

Shocks in collisional media are often considered to be discontinuities with no internal structure. It has been shown, however, that the transition layers of hydrodynamic~\cite{Hydro1,Hydro2} and magnetohydrodynamic shocks~\cite{MHD} support surface waves. These surface waves can grow to an amplitude that allows them to emit acoustic waves. 

Shocks are also found in dilute space plasmas where binary collisions are infrequent. The charged plasma particles interact via macroscopic electromagnetic fields, which are induced by the electric currents associated with the collective motion of particles. Shocks in collisionless plasma differ from their collisional magnetohydrodynamic counterparts in various ways. They do not necessarily establish complete thermal equilibrium during the shock crossing, they reflect some of the incoming upstream particles, generating wave turbulence upstream of the shock, and they can collapse and reform~\cite{Lembege,Hoshino,Chapman}. The review in~\cite{Treumann} provides a comprehensive overview of their properties. 

We focus on waves and instabilities affecting magnetized collisionless subcritical perpendicular fast magnetosonic shocks. They are sustained by their electric cross-shock potential and do not require additional means to dissipate the directed flow energy of the inflowing upstream plasma. They can reflect some of the inflowing particles, but the beam these particles form is dilute and does not carry much energy upstream. The faster supercritical shocks reflect more ions~\cite{Ramp}. 

The electric current associated with the shock-reflected ion beam leads to the growth of a magnetosonic solitary wave upstream of the subcritical shock. Once this wave breaks, it can change into a new shock, which lets the original shock collapse~\cite{Gueroult}. 

Perpendicular subcritical shocks are mediated by electrostatic lower-hybrid waves, which form the extension of the fast magnetosonic mode to high frequencies. The faster supercritical perpendicular shocks are sustained by ion gyromotion in combination with the cross-shock potential. Subcritical shocks have a thin transition layer for the density and the magnetic field. Both values change from the upstream value to the downstream value over tens of electron thermal gyroradii. We refer to these intervals as the density ramp and the magnetic field ramp. Both ramps can have an overshoot with density and magnetic field values that exceed the downstream ones. 

Changes in the magnetic field across the ramp as well as the beam of shock-reflected ions yield electric currents. Electrostatic and electromagnetic waves grow and dissipate some of the electric currents~\cite{GaryBiskamp}. A wide range of wave modes such as electron-cyclotron harmonic waves, whistler waves, ion-acoustic waves, and Alfv\'en-type waves are observed in the shock ramp and foot~\cite{STEREO,BowShock1,BowShock2}. The shock foot is the interval ahead of the shock occupied by the shock-reflected ion beam. The Alfv\'en-type waves in the ramp cause significant shock rippling. No rippling of subcritical shocks was observed in~\cite{Hanson}. 

The beam of ions reflected by a perpendicular shock can drive electron-cyclotron harmonic waves upstream of the shock~\cite{Drift1,Drift2}. These waves are also observed in the current sheet 
on the upstream-facing side of the magnetic ramp of subcritical perpendicular shocks, while lower-hybrid waves grow on the opposite side~\cite{DriftInstabilities}. The boundary of a subcritical shock can perform weakly damped oscillations at a frequency near the lower-hybrid frequency~\cite{DriftInstabilities}. Hybrid simulations showed that, in the case of supercritical shocks, the oscillations can also involve the Alfv\'en wave~\cite{Lowe}.

If the magnetic field upstream of a supercritical shock is not strictly perpendicular to the shock normal, the shock-reflected ion beam can drive the modified two-stream instability (see~\cite{Muschietti} for a recent analysis). A dense shock-reflected ion beam induces an electric field upstream of the shock, which causes the electrons to drift relative to the inflowing upstream ions. The drift between electrons and upstream ions and the drift between electrons and the shock-reflected ion beam can trigger wave growth. A wide range of PIC simulation studies of the MTSI ahead of supercritical magnetized shocks exist~\cite{Scholer,Hellinger,Matsukiyo,Lembege2,Yang}.

Waves similar to oblique Whistler waves, which grew on the inverse lower-hybrid frequency time scale and propagated along the shock boundary, were found in the 2D PIC simulation study in~\cite{MyNJP}. In this simulation, the background magnetic field pointed perpendicularly to the shock normal and formed an angle $45^\circ$ with the simulation plane normal. 
Rotating the magnetic field into the simulation plane gave the phase-standing whistler wave in~\cite{Hellinger}. Both waves had a wave vector component along the shock normal, which let them keep up with the shock.

The electromagnetic gradient drift instability examined in~\cite{Drift3}, which is an extension of the lower-hybrid drift instability~\cite{Drift4,Drift5} to oblique wave propagation angles, can account for both observations. The instability is caused by a reactive coupling between the oblique whistler wave and the ion-acoustic wave. We refer to the coupled wave as a hybrid wave. Hybrid waves propagate if their wave vector is oblique to the background magnetic field. They grow aperiodically in the model in~\cite{Drift3} if their wave vector points along it. The high phase speed of the oblique whistler wave implies that such coupling can only occur in a limited band of wave numbers. The parametric study in~\cite{MyNJP} found that the wave no longer grows if its wavelength is less than the cutoff value predicted by~\cite{Drift3} but noted that discrepancies in the exponential growth rate of the wave required a more thorough investigation. 

In this work we explore the growth of hybrid waves in the ramp of a perpendicular subcritical shock with 1D and 2D PIC simulations and relevant solutions of the linear dispersion relation. All shock simulations employ a background magnetic field, which is oriented orthogonally to the average shock normal and forms a $45^\circ$ angle with the simulation plane normal. Our results are as follows. 

We perform two 2D PIC simulations of shocks that propagate into an upstream plasma, in which the magnetic pressure exceeds the electron thermal pressure by a factor of 17. We compare a simulation with an ion-to-electron mass ratio of 400 with one with 1836 with otherwise identical plasma parameters. Both shocks have the fast magnetosonic Mach number 1.35, which is well below the reference value 2.76 for perpendicular MHD shocks~\cite{Critical1} and below the value 2 at which kinetic perpendicular shocks stop being laminar~\cite{Critical2}. In both simulations, the shock front is mediated by a dispersive steepened fast magnetosonic wave and no ions are reflected. 

We measure the electron drift velocity in the magnetic ramp and use it together with the wavelength resolved by the simulations along the shock boundary to set up a 1D PIC simulation. The 1D simulation shows wave growth at a rate close to that predicted by the linear stability analysis~\cite{Muschietti}. The time scales resolved by the 2D PIC simulation with the reduced mass ratio and probably also that with the correct mass ratio are long enough to let hybrid waves grow in the magnetic ramps of the shocks. No drift waves grow in these 2D simulations.

We perform a third 2D simulation with the mass ratio 1836, keeping all plasma parameters the same except the temperature. The temperatures of electrons and protons are increased by a factor of 10. The simulation tracks a shock with the fast magnetosonic Mach number 1.91, which is still laminar. Its density ramp is steeper than the magnetic ramp and it reflects some of the upstream protons. Even though these features are also found at supercritical shocks~\cite{Yang}, the rapid shock formation and ion phase space density distributions identify the shock as subcritical. 
The diamagnetic drift of electrons, which is caused by the $E \times B$ drift in the thermoelectric field of the density ramp if only electrons are magnetized, results in a drift speed with a higher Alfv\'enic Mach number than in the first two shock simulations, which accelerates the wave growth~\cite{Muschietti}. A hybrid wave grows in the density ramp and propagates along the shock plane, driving oblique Whistler waves that expand upstream and downstream of the shock transition layer. 

A series of three two-dimensional PIC simulations, which use identical initial plasma parameters and different numbers of particles per cell, model a shock with the larger Mach number $\approx 2$. All simulations show a faster and non-exponential growth of the hybrid wave, which might be caused by geometric effects or an electric current that changes in time. They also show an increasing delay of the onset of the hybrid wave growth and a shock speed that decreases by a few percent with an increasing number of particles per cell. The delayed wave growth can be explained with decreasing amplitudes of the field fluctuations, which set the amplitude of the seed wave. The decreasing shock speed might be caused by reduced electron scattering due to lower noise amplitudes.

Our manuscript is structured as follows. Section~2 summarizes relevant aspects of the MTSI and the obliquely propagating electromagnetic drift instability and compares the exponential growth rates obtained from solving the dispersion relation to results from PIC simulations. Section~3 examines shocks with different Mach numbers and magnetization levels of the upstream plasma. Section~4 discusses our findings.  

\section{Linear theory and simulation setup}
 
The whistler wave is circularly polarized and electromagnetic if its wave vector $\mathbf{k}$ points along the background magnetic field $\mathbf{B}_0$. Its dispersion relation has a resonance at the electron gyrofrequency $\omega_{ce}=eB_0/m_e$ if $\omega_{ce}$ is below the electron plasma frequency $\omega_{pe}=(e^2n_0/m_e\epsilon_0)^{1/2}$ ($e,m_e,n_0,\epsilon_0,\mu_0$: elementary charge, electron mass, electron number density, vacuum permittivity and permeability). 

Whistler waves resonate with an electron if their Doppler-shifted frequency is close to the electron gyrofrequency $\omega_{ce}$. In thermal plasma, the characteristic electron speed along the magnetic field is $v_{te}=(k_B T_e / m_e)^{1/2}$ ($k_B,T_e$: Boltzmann constant and electron temperature). The resonance condition for electrons with the speed $v_{te}$ along $\mathbf{B}_0$ is $\omega = \omega_{ce} - kv_{te}$; whistler waves are damped by electrons if $\omega \gtrsim \omega_{ce} - kv_{te}$.

In the electrostatic limit and for $\mathbf{k} \perp \mathbf{B}_0$ we obtain the electrostatic slow mode that resonates at the lower-hybrid frequency $\omega_{lh} = ((\omega_{ce}\omega_{ci})^{-1}+ \omega_{pi}^{-2})^{-1/2}$. We consider ions with mass $m_i$, ionization number $Z$, and number density $n_i=n_0/Z$. The ion gyrofrequency is $\omega_{ci}=ZeB_0/m_i$ and the ion plasma frequency $\omega_{pi}=(n_iZ^2e^2/\epsilon_0m_i)^{1/2}$. 

If the electromagnetic tensor components of the dispersion relation are taken into account, the electrostatic slow mode goes over into the fast magnetosonic wave at low $k$. As we decrease the angle $\theta$ between $\mathbf{k}$ and $\mathbf{B}_0$ from $90^\circ$ to 0, this combined wave branch goes over into the electromagnetic whistler wave branch. 

The ion-acoustic speed for electrons with the adiabatic index $\gamma_1=1$ and ions with the adiabatic index $\gamma_2=3$ (see~\cite{adiabatic} for a verification by PIC simulations) is $c_s=(k_B(ZT_e + 3T_i)/m_i)^{1/2}$ ($T_i$: ion temperature). The Alfv\'en speed is $v_A=B_0/(\mu_0m_in_i)^{1/2}$. The fast magnetosonic speed is $v_{fms}=(c_s^2+v_A^2)^{1/2}$. 

Whistler and ion-acoustic waves are decoupled if the unmagnetized ions and the magnetized electrons are at rest. They can couple if electrons drift relative to ions. In the case of the drift instability discussed in~\cite{Drift3}, the wave branch of forward-propagating ion-acoustic waves couples to the Doppler-shifted backward-propagating oblique whistler wave branch in a limited wavenumber interval. We refer to the coupled waves as hybrid waves as their dispersive properties differ from those of the uncoupled modes.  

We address the growth of hybrid waves in the transition layer of a perpendicular subcritical shock. We exploit the similarity between the drift instability in \cite{Drift3} and the MTSI in \cite{Muschietti} and analyse the wave growth in the framework of the MTSI, which does not require a spatial gradient. In the case of the drift instability, all ions drift relative to the electrons. We use a kinetic approach for the magnetized electrons and model ions as a single drifting cold beam (see Appendix 1 in \cite{Muschietti}). We consider protons with $m_i/m_e = 1836$, singly charged ions with $m_i/m_e = 400$, and fully ionized nitrogen with $Z=7$ and $m_i/m_e=25704$ modeled in~\cite{MyNJP}. 

\subsection{Singly charged ions}

Electrons and ions have the temperatures $T_e = 100$~eV and $T_i=10$~eV. The value $n_0=10~\mathrm{cm}^{-3}$ and $B_0=82$~nT give the plasma $\beta_{e,i} = n_0k_B T_{e,i}/(B_0^2/2\mu_0)$ values $\beta_e=0.06$ for the electrons and $\beta_i=\beta_e / 10$ for the ions.  
 
The expected exponential growth rates are compared to those computed by 1D particle-in-cell (PIC) simulations with the EPOCH code~\cite{EPOCH}. The box length $L_{1X} = 41.6 \lambda_e$ ($\lambda_e = c/\omega_{pe}$: electron skin depth) is resolved by 3500 cells. Its periodic boundary conditions imply that the resolved wave numbers are $k_0 = 2\pi \lambda_e /L_{1X}=0.15$ or multiples thereof. Electrons and ions are each represented by 100 computational particles (CPs) per cell. Electrons are at rest in the simulation box. Ions move with the mean velocity $\mathbf{v}_0=(2, 0, -2) \times 10^6$~m/s and $v_0 = |\mathbf{v}_0|$. The magnetic field vector is $\mathbf{B}_0=(B_0,0,B_0)/\sqrt{2}$. Since the 1D simulation resolves only the x-direction, wave propagation is limited to an angle of $45^\circ$ relative to $\mathbf{B}_0$. The ion's net current is cancelled by an oppositely directed spatially uniform electric current introduced in Amp\`ere's law during the field update. This approach is valid during the initial stage of the instability, when spatial density and velocity modulations of the ion beam are small and when the beam velocity vector has not rotated much. 

\begin{figure}[ht]
\includegraphics[width=\columnwidth]{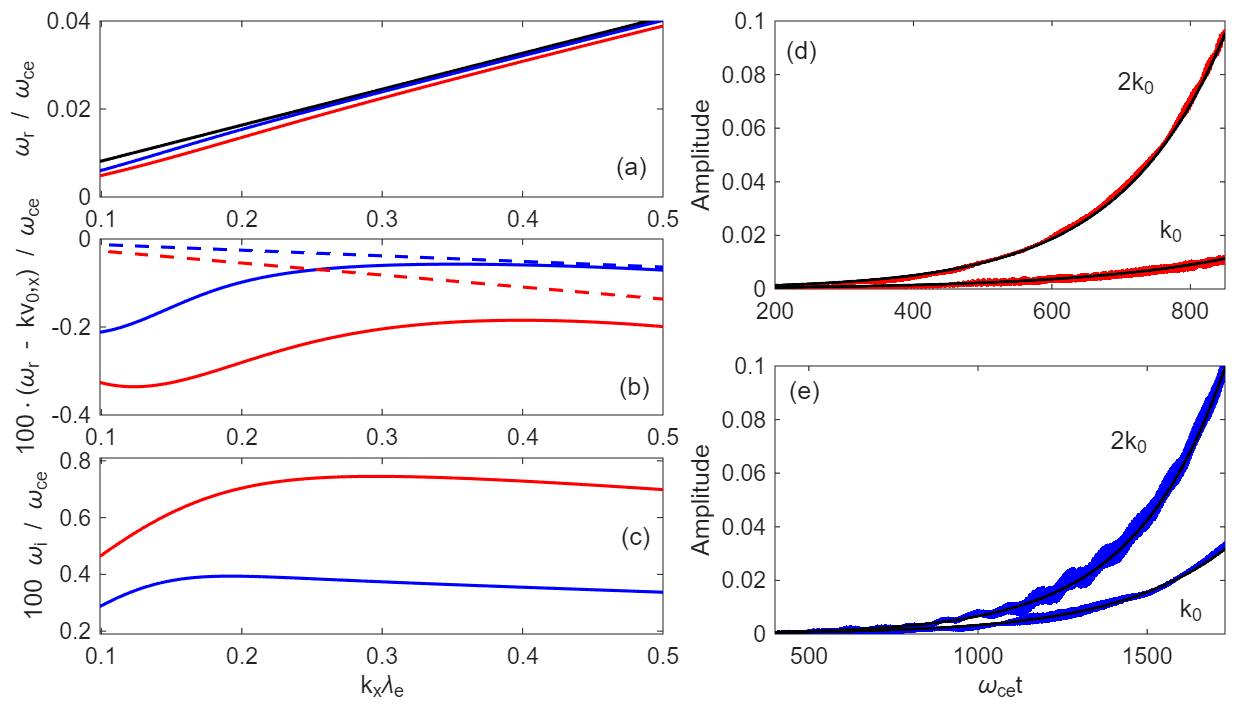}
\caption{Hybrid wave dispersion in the plasma with $T_e=100$~eV and $T_i=10$~eV for the ions with $m_i=400m_e$ (red) and $m_i =1836m_e$ (blue) and growth rates estimated from PIC simulations.~(a) The real frequencies $\omega_r$ and the projected beam speed $k_x v_{0,x}$ (black).~(b) The Doppler-shifted real frequency $\omega_r' = \omega_r - k_x v_{0,x}$ and $-k_xv_{ti}$ (dashed lines).~(c) The exponential growth rates $\omega_i$. 
The Fourier transforms of the magnetic $B_y$ components at the wave numbers $k_0$ and $2k_0$, together with exponentially growing functions, are shown for the mass ratios 400 and 1836 in~(d, ~e), respectively.~(d) fits exponentials with the growth rates $\omega_i / \omega_{ce}= 6.5 \times 10^{-3}$ and $4.5\times 10^{-3}$.~(e) fits exponentials with the growth rates $\omega_i / \omega_{ce}=3.1 \times 10^{-3}$ and $3.7\times 10^{-3}$ to both curves.}
\label{fig1}
\end{figure}

Figure~\ref{fig1} shows the exponential growth rates of the hybrid waves in the cool plasma. 
The waves with $k_0=0.15$ and $2k_0$ are shown. Figure~\ref{fig1}(a) compares the real wave frequencies $\omega_r$ to the dispersion relation $k_x v_{0,x}$ of the ion beam with mean speed $v_{0,x}=2\times 10^6$~m/s. The values of $\omega_r$ remain below the beam dispersion relation over the considered band of wave numbers; oblique whistler waves, which have phase speed $\omega / k > 0$ in the rest frame of the electrons, couple to the ion-acoustic wave with phase speed $\omega / k < 0$ in the rest frame of the ions to form hybrid waves. 

Figure~\ref{fig1}(b) compares the Doppler shifted values of $\omega_r$ to the ion thermal speed. In the rest frame of the ions, $|(\omega_r -\mathbf{k}\cdot \mathbf{v}_0) / k|$ of the hybrid waves exceeds the ion thermal speed for the displayed $k$-interval. In the case of $m_i/m_e=1836$, the difference becomes small at large $k$. The hybrid wave is weakly Landau-damped by ions at $k\lambda_e \le 0.3$ since their phase speed is large compared to the ion thermal speed $v_{ti}$. Wave damping by gyro-resonant electrons is weak for these low wavenumbers and frequencies~\cite{Muschietti} and accounted for by the kinetic electron model in our solver for the linear dispersion relation. Figure~\ref{fig1}(c) shows the exponential growth rates $\omega_i \ll \omega_{ce}$ of the hybrid waves.

Growth rates of the hybrid wave's $B_y(k,t)$ component are obtained from the spatial Fourier transform of the time series $B_y(x,t)$ provided by the PIC simulations. Figure~\ref{fig1}(d) shows that the magnetic $B_y$ field grows at the exponential rates $4.5\times 10^{-3}\omega_{ce}$ at $k_0$ and $6.5\times 10^{-3}\omega_{ce}$ at $2k_0$, which correspond to 75\% and 90\% of those in Fig.~\ref{fig1}(c). Figure~\ref{fig1}(e) shows that the hybrid wave with $2k_0$ grows at the rate $3.7~\times 10^{-3}\omega_{ce}$ predicted by Fig.~\ref{fig1}(c). That at $k_0$ grows at the rate $3.1\times 10^{-3}\omega_{ce}$, which is 80\% of the value expected from Fig.~\ref{fig1}(c). Apart from the hybrid wave with $2k_0$ and $m_i=1836m_e$, which grows fastest relative to $\omega_{ci}$, the hybrid waves grow slower than predicted by the solution of the linear dispersion relation.

The displayed time intervals $\omega_{ce}t = 820$ and $\omega_{ce}t=1730$ in Figs.~\ref{fig1}(d,~e) amount to 0.33 and 0.15 of an ion gyro-period $2\pi / \omega_{ci}$. In particular, for the case $m_i / m_e = 400$, the ion gyration cannot be neglected. A decreasing ion mean velocity along $x$, which is not accounted for by the solution of the linear dispersion relation, is likely to contribute to the lower growth rates of the hybrid waves observed in the PIC simulations. 

If the drift speed of the ion beam does not exceed $v_{te}$, electron Landau damping reduces the growth rate of the electron-cyclotron drift instability and instabilities involving waves on the Langmuir/upper-hybrid wave branch, making the hybrid wave instability the dominant one. Exponential growth rates of the hybrid waves increase with the Alfv\'enic Mach number of the drift velocity~\cite{Drift3}. A drift velocity $v_0 \lesssim v_{te}$ and $v_0 \gg v_A$ can be realised in a plasma with a large $\beta_e \propto (v_{te}/v_A)^2$. 

\begin{figure}[ht]
\includegraphics[width=\columnwidth]{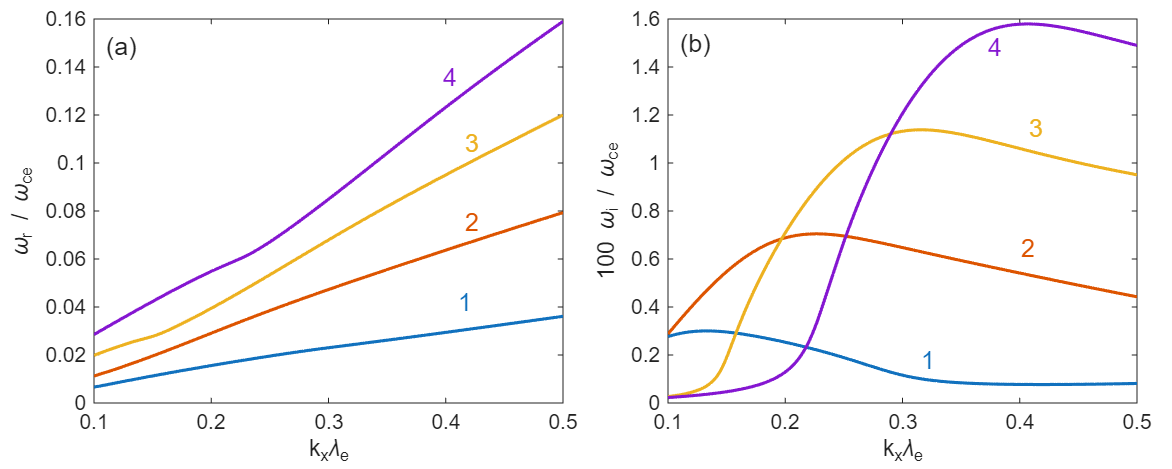}
\caption{Hybrid wave dispersion in plasma with $T_e=1$~keV and $T_i=100$~eV for protons with $m_i=1836m_e$. The magnetic field strength and orientation and, thus, $v_A$ are identical to the values in Fig.~\ref{fig1}. Panels~(a, b) show the real part $\omega_r$ and imaginary part $\omega_i$ of the hybrid wave frequency, respectively. The labels correspond to $j$ in the drift speed $j|\mathbf{v}_0|$. }
\label{fig2}
\end{figure}

We test this by increasing electron and proton temperatures by a factor of 10. The linear dispersion relation is solved for the drift speeds $j\mathbf{v}_0$ with integer multiples $j=$1,~2,~3,~4. The largest drift speed $4|\mathbf{v}_0|$ equals 0.85$v_{te}$. Figure~\ref{fig2} shows the real and imaginary parts of the wave frequency for the four drift speeds. The exponential growth rate of the waves is about 10\% of their oscillation frequency.
The increasing drift speed increases the wave frequency in the electron frame of reference and pushes the wavenumber interval with the fastest wave growth to larger $k$. The largest growth rate for the hot plasma and drift speed $4|\mathbf{v}_0|$ exceeds that in Fig.~\ref{fig1}(c) for $m_i=1836m_e$ by a factor 4. This peak growth rate is reached at $\lambda \approx 16\lambda_e$ or $0.37\lambda_i$. 

\subsection{Fully ionized nitrogen}

A series of PIC simulations in~\cite{MyNJP} addressed the growth of hybrid waves in the transition layer of a perpendicular subcritical shock. The hybrid waves propagated at the angle $45^\circ$ relative to $\mathbf{B}_0$ with $B_0=0.85$~T. The shocks expanded into upstream plasma with an electron temperature $T_e=1$~keV, electron density $n_e=10^{15}\mathrm{cm}^{-3}$, and fully ionized nitrogen with a temperature $T_i = T_e/5$ and number density $n_i=n_e/7$. The ion drift speed in the shock transition layer was $0.42v_{te}$ or $2\mathbf{v}_0$. Three simulations were performed, which differed in the box length along the shock boundary that was aligned with $y$. We denote wave numbers of hybrid waves with $k_x$ to make them consistent with the work presented in this section. The largest box resolved a wave with $k_x\lambda_e=0.175$. The intermediate and small boxes resolved $k_x\lambda_e\approx 0.23$ and 0.35, respectively. We solve the linear dispersion relation for hybrid waves with drift speed $\mathbf{v}_0$, $2\mathbf{v}_0$, and $3\mathbf{v}_0$. 

\begin{figure}[ht]
\includegraphics[width=\columnwidth]{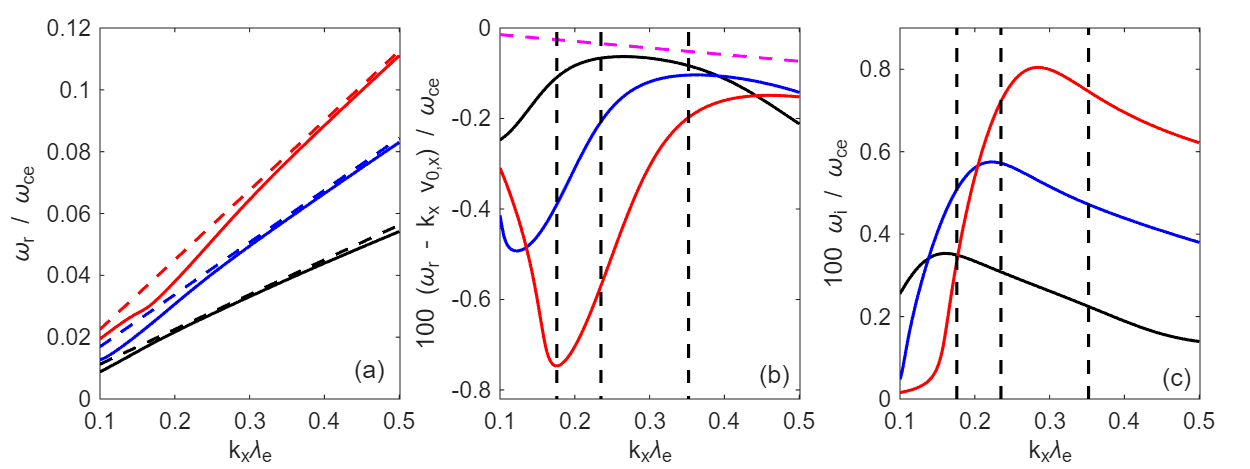}
\caption{Solution of the linear dispersion relation:~(a) shows the real part of the wave frequency $\omega_r$ for the three drift speeds $\mathbf{v}_0$ (black), $2\mathbf{v}_0$ (blue), and $3\mathbf{v}_0$ (red). The beam dispersion relations $\omega = k_xv_{0,x}$ are overplotted as dashed lines with the same color. Panel~(b) compares the Doppler-shifted wave frequencies $\omega_r' = \omega_r - k_xv_{0,x}$ to $v_{ti}k_x$. Panel~(c) shows the exponential growth rates of the hybrid waves. The vertical dashed black lines in~(b,~c) correspond to the smallest resolved wave numbers in the simulations in Ref.~\cite{MyNJP}.}
\label{fig3}
\end{figure}

Figure~\ref{fig3} shows the solution of the linear dispersion relation.
The real frequencies $\omega_r$ in Fig.~\ref{fig3}(a) and exponential growth rates $\omega_i$ in ~\ref{fig3}(c) grow similarly to their counterparts in Fig.~\ref{fig2}. A similar exponential growth rate and a lower ion gyro-frequency increase the realism of the plasma approximation by an unmagnetized ion beam drifting across magnetized electrons. The wave phase speeds of the growing waves measured in the rest frame of the ions exceed the ion thermal speeds in the displayed wavenumber range. However, Landau damping on the ions may not be negligible for $k_x\lambda_e \gtrsim 0.35$. 

The blue curves in Fig.~\ref{fig3} are most relevant for the simulations in~\cite{MyNJP} and the three vertical dashed lines show the smallest wavenumbers the boxes resolved. Hybrid waves grew in the 2D simulation boxes that correspond to the left two vertical dashed lines. No hybrid waves grew in the smallest box (right dashed vertical line). 

In the case of the largest simulation box in \cite{MyNJP}, the hybrid wave should grow at a rate $\approx 0.005\omega_{ce}$ or $18.4\omega_{ci}$, which is 2.5 times less than what was observed. The instability grows in the shock transition layer, which has a larger plasma density and magnetic field amplitude than the upstream plasma considered in our analysis. A larger plasma density and magnetic field amplitude close the gap between the predicted and observed exponential growth rates. The growth rate of the hybrid wave in the simulation box that resolved $k_x\lambda_e\approx 0.23$ was close to that in the largest box, which is compatible with Fig.~\ref{fig3}(c), which shows growth rates that don't vary much in this wavenumber band. The phase speed of the hybrid wave at $k_x\lambda_e = 0.175$ is about 6 times $v_{ti}$, which is close to what was observed in the PIC simulation in \cite{MyNJP}. 

The hybrid wave should have grown even in the small simulation box. However, since the phase speed of the blue curve at $k_x\lambda_e = 0.35$ in Fig.~\ref{fig3}(b) is only about $2v_{ti}$, the growing wave will interact with the ions even at a low amplitude, causing ion Landau damping.

\subsection{Simulation setup}

\begin{figure}[ht]
\includegraphics[width=\columnwidth]{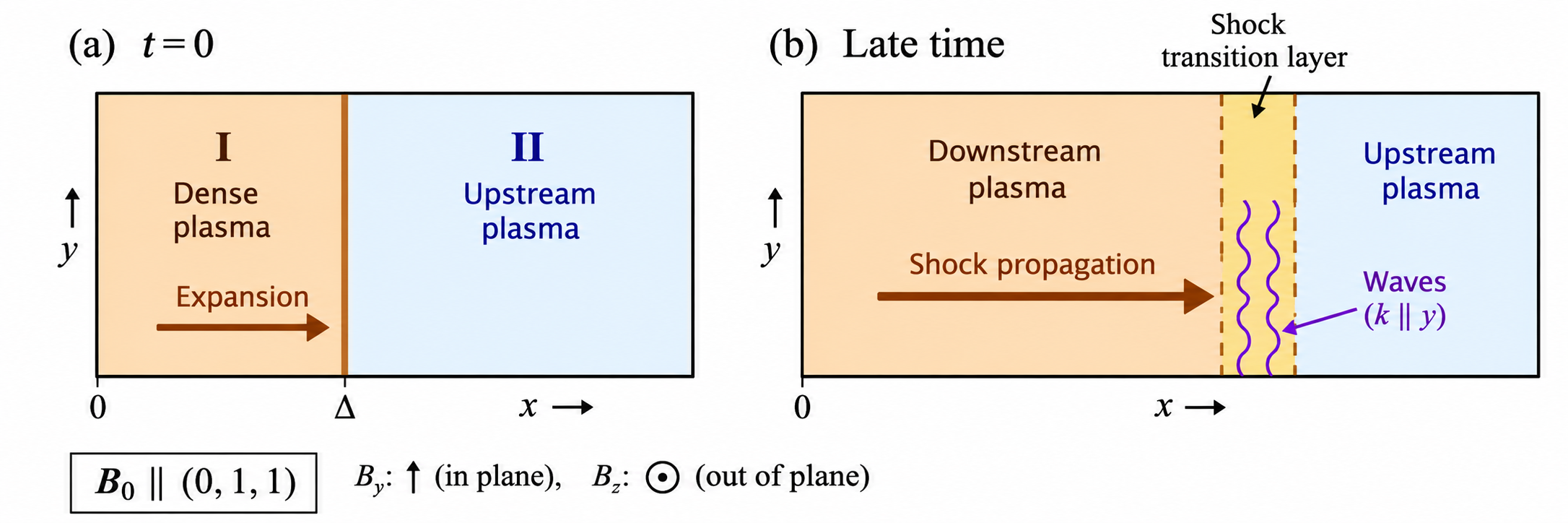}
\caption{Simulation schematics:~(a) shows the initial plasma configuration for $x\ge 0$ The electrons are hotter and the plasma is denser in domain~I than in domain ~II. The thermal pressure jump across $x=\Delta$ drives the plasma expansion. A spatially uniform magnetic field $\mathbf{B}_0$ points orthogonally to $x$ and forms an angle of $45^\circ$ with the $y$ axis. The magnitude of the thermal pressure jump sets the expansion speed and varies across the simulations.~(b) In time a shock forms between the expanding and upstream plasma. Electric currents in the shock transition layer can drive waves with wave vectors, which are aligned with $y$ and form an angle of $45^\circ$ relative to $\mathbf{B}_0$. The setup is symmetric around $x=0$ and the boundary conditions are periodic.}
\label{fig4}
\end{figure}

Shocks are launched by a jump in the thermal pressure as illustrated in Fig.~\ref{fig4}.
The width of domain~I, the thermal pressure jump, and the domain size varies between the simulations. The electron temperature in domain~I is higher than in domain~II to increase the thermal pressure jump and reduce effects due to the self-heating instability. 

The initial conditions of the 2D simulations are listed in Table~\ref{table1}.
\begin{table}
\begin{tabular}{|l|l|l|l|l|l|l|l|}
\hline
Run & Size in $\lambda_e$ & $\Delta$ in $\lambda_e$ & Size in cells & CPs & $T_{e,I}$ & $T_{e,II}$ & $n_e/n_0$ in I  \\
\hline
1 & 214.0 $\times$ 20.8 & 17.8 & 18000 $\times$ 1750 & 9 & 400 eV & 100 eV & 30 \\
2 & 118.9 $\times$ 20.8 & 9.5 & 10000 $\times$ 1750 & 36 & 400 eV & 100 eV & 30 \\
\hline
3 & 189.1 $\times$ 20.8 & 47.5 & 5000 $\times$ 550 & 36 & 4 keV & 1 keV & 20 \\
\hline
4 & 189.1 $\times$ 20.8 & 47.5 & 5000 $\times$ 550 & 36 & 4 keV & 1 keV & 30 \\
5 & 189.1 $\times$ 20.8 & 47.5 & 5000 $\times$ 550 & 72 & 4 keV & 1 keV & 30 \\
6 & 189.1 $\times$ 20.8 & 47.5 & 5000 $\times$ 550 & 144 & 4 keV & 1 keV & 30 \\
\hline
\end{tabular}
\caption{The setup of the two-dimensional PIC simulations. The box width along $y$ gives the smallest resolved wavenumber $k_y \lambda_e = 0.3$. The number of computational particles (CPs) is given per species per cell. The electron density upstream $n_0=10\mathrm{cm}^{-3}$ and $B_0=81.9$ nT. The dense plasma has an electron density $n_e$ that is 20 or 30 times higher than $n_0$ and its electron temperature is 4 times higher. Simulation runs 1 and 2 have a $\beta_e = 0.06$. Runs 3-6 have a $\beta_e=0.6$. In all simulations, $\beta_i = \beta_e / 10$. Run~1 uses a reduced mass ratio $m_i/m_e=400$. All others have $m_i/m_e=1836$.}
\label{table1}
\end{table}
The size gives the total simulation box size. The total width of the dense plasma is $2\Delta$ and it its distribution is symmetric around $x=0$. We follow the shock that propagates through the domain $x\ge 0$. 

\section{Shock simulations}

In what follows, we model only singly charged ions. The ion number density thus equals the electron number density $n_0$. We refer to ions with $m_i/m_e=1836$ as protons.

\subsection{Simulation Run 1}

Simulation run~1 employs a reduced mass ratio, giving the Alfv\'en speed $v_A=1.21\times 10^6$ ~m/s, ion-acoustic speed $c_s = 2.39\times 10^5$~m/s, and the fast magnetosonic speed $v_{fms}=1.23\times 10^6$~m/s.  

\begin{figure}
\includegraphics[width=\columnwidth]{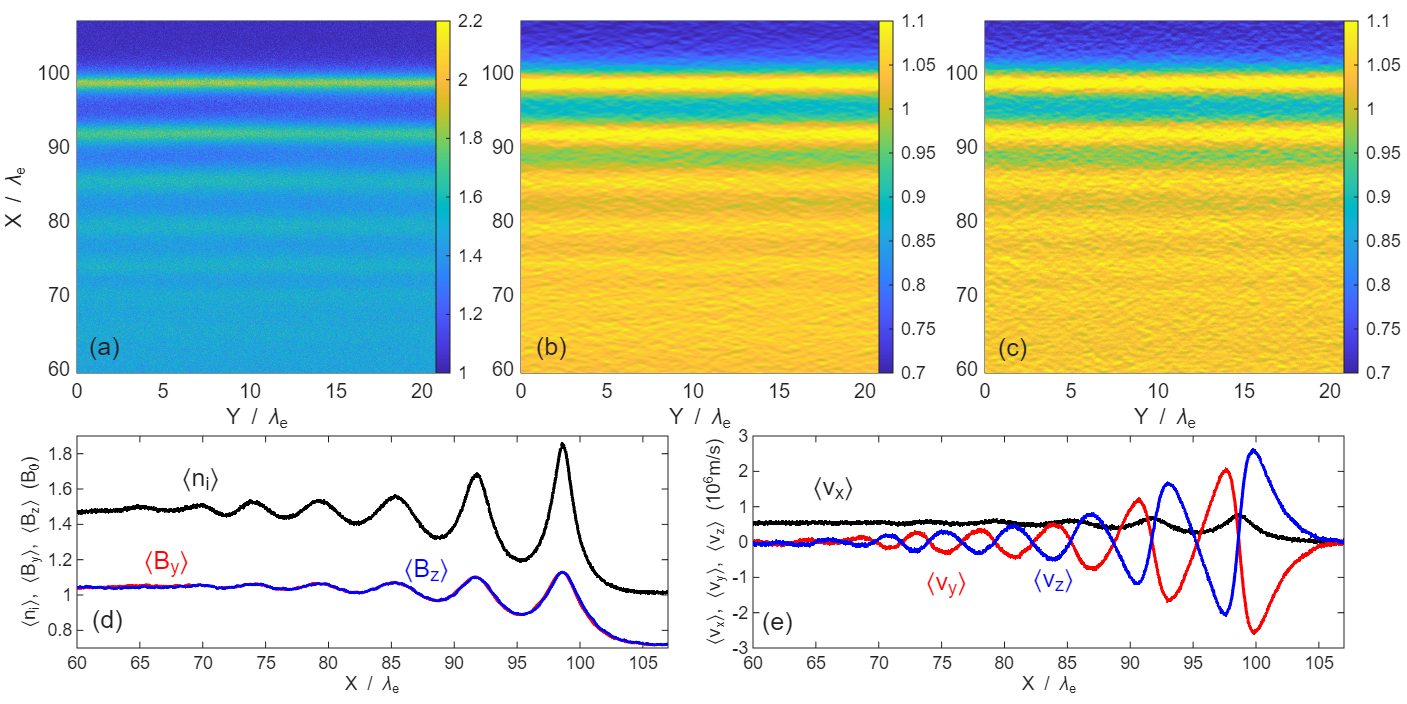}
\caption{The shock at the time $t\omega_{ce}=1355$:~(a) shows the ion density in units of $n_0$.~(b,~c) show $B_y$ and $B_z$ in units of $B_0$, respectively.~(d) shows the y-average of the ion density and the magnetic $B_y$ and $B_z$ components in units of $B_0$. The magnetic field amplitudes are almost identical.~(e) shows the y-averaged mean electron velocity components $v_x$, $v_y$, and $v_z$ expressed in units of $10^6$~m/s.}
\label{fig5}
\end{figure}

Figure~\ref{fig5} shows the shock at the time $t\omega_{ce}=1355$ when the simulation ended. 
Comparing the leading density peaks at $t\omega_{ce}=1258$ (not shown) and 1355 in Fig.~\ref{fig5}(a) gives the shock speed 1.35$v_{fms}$. The ion density peaks occur at the same positions $x$ as the magnetic field peaks in Figs.~\ref{fig5}(b,~c). A magnetic field that is in phase with the ion density and has a wave vector $k\parallel x$ that is orthogonal to $\mathbf{B}_0$ is characteristic for a fast magnetosonic wave. 
The wave is planar showing no evidence of a hybrid wave propagating along $y$. 

The y-averaged ion density and magnetic field components $B_y$ and $B_z$ in Fig.~\ref{fig5}(d) are only weakly compressed by the low-Mach number shock. All components show a spatial variation that is a spatially damped sine wave. More specifically, the shape and width of the density and magnetic field peaks are the same.

Figure~\ref{fig5}(e) shows the y-averaged electron mean velocity components $\langle v_x \rangle$, $\langle v_y \rangle$, and $\langle v_z \rangle$. Far downstream of the shock, the mean velocity along $x$ is $0.45v_{fms}$, while the other components vanish. Oscillations of $\langle v_x \rangle$ follow the ion density oscillations while those in $\langle v_y \rangle$ and $\langle v_z \rangle$ are correlated with changes in the magnetic field. Their amplitudes reach peak values $2.5 \times 10^6$~m/s and exceed $2 \times 10^6$~m/s over an interval with width $2\lambda_e$. The peak speed of each velocity component corresponds to the Alfv\'en Mach number 2, which implies a low exponential growth rate; no hybrid mode grows in spite of the large seed magnetic field fluctuations caused by the low number of CPs per cell. According to Fig.~\ref{fig1}(d) and, even if we take into account that the wave grows only after the shock fully formed, the simulation time $t\omega_{ce}$ should be long enough to let a wave with $k_y\lambda_e=0.3$ ($2k_0$ in Fig.~\ref{fig1}) grow to a detectable amplitude. The shock propagates at a speed that is 50\% of the peak drift speed of the electrons along $y$. Waves, which grow along $y$, can probably not keep up with the shock. 

\subsection{Simulation Run 2}

In what follows, all simulations employ the proton-to-electron mass ratio $m_i/m_e=1836$. It decreases the Alfv\'en speed to $v_A=5.65\times 10^5$~m/s, the ion-acoustic speed to $c_s=1.12\times 10^5$~m/s, and the fast magnetosonic speed to $v_{fms}=5.76\times 10^5$~m/s.  

\begin{figure}
\includegraphics[width=\columnwidth]{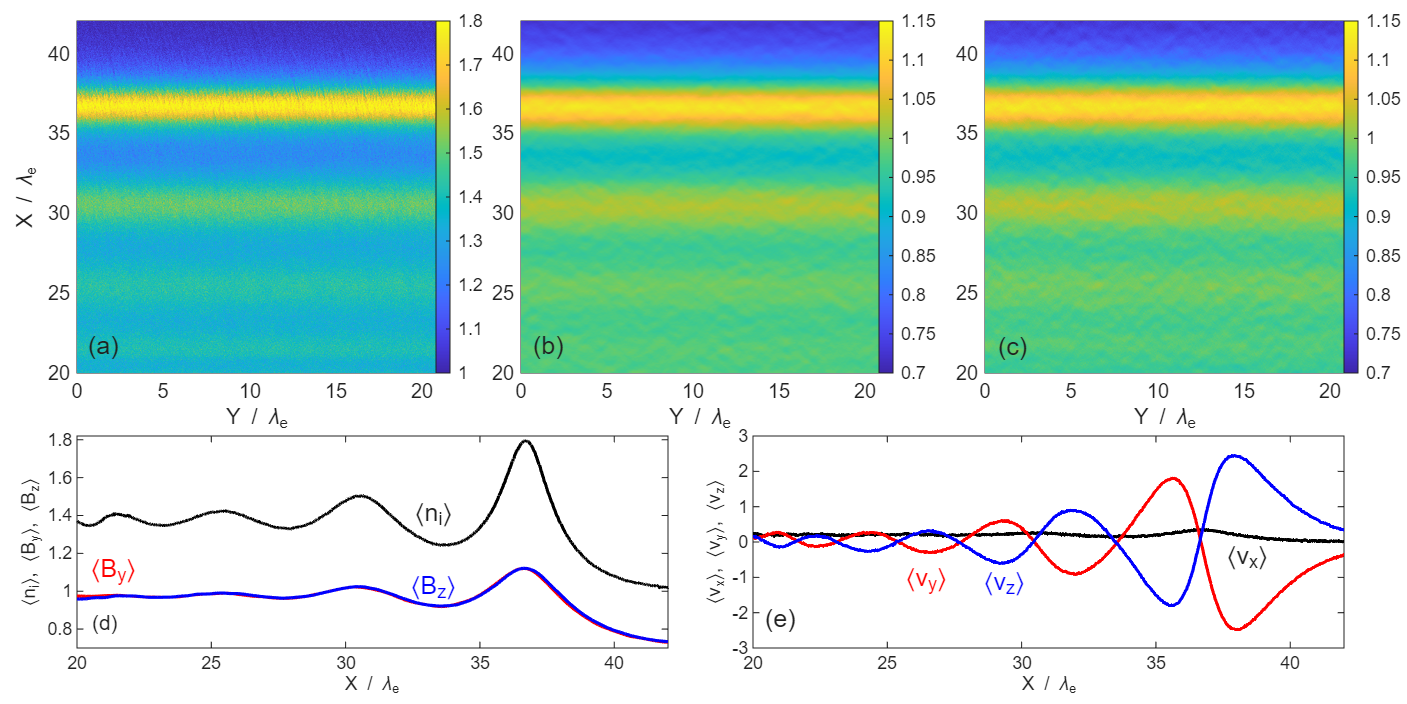}
\caption{The shock at time $t\omega_{ce}=1137$:~(a) shows the proton density in units of $n_0$.~(b,~c) show $B_y$ and $B_z$ in units of $B_0$, respectively.~(d) shows the y-average of the proton density and the magnetic $B_y$ and $B_z$ components in units of $B_0$. The magnetic field amplitudes are almost identical.~(e) shows the y-averaged mean electron velocity components $v_x$, $v_y$, and $v_z$ expressed in units of $10^6$~m/s.}
\label{fig6}
\end{figure}

Figure~\ref{fig6} shows the shock at time $t\omega_{ce}=1137$. Its speed averaged over the time interval from $t\omega_{ce}=$ 1055 (not shown) to 1137 is $1.35v_{fms}$. The correlation between the leading density peak in Fig.~\ref{fig6}(a) and the magnetic field peaks in Figs.~\ref{fig6}(b,~c) demonstrate that the shock is also mediated by a steepened fast magnetosonic mode. Its wave length is given by the separation of the leading density peak and the first one trailing it in Fig.~\ref{fig6}(d). The separation $\approx 6\lambda_e$ equals that in Fig.~\ref{fig5}(d). The amplitude decreases faster with distance from the shock.  
The compression of the plasma and magnetic field are comparable to that of the shock in simulation Run 1. 

Figure~\ref{fig6}(e) shows that the velocity oscillations along $y$ and $z$ are practically identical to that in simulation Run 1. The oscillation amplitude $\langle v_x \rangle$ $\approx 2 \times 10^5$~m/s and mean velocity $0.35v_{fms}$ downstream of the shock are smaller than in simulation Run~1 because of the larger ion mass.

Simulation Run~2 shows no hybrid mode growth even though at least its onset should be visible according to Fig.~\ref{fig1}(e). The low Alfv\'enic Mach number 4.4 of the peak values of $\langle v_y\rangle$ and $\langle v_z \rangle$ and a shock speed that is 30\% of the peak drift velocity along $y$ might again be responsible for its absence.   

\subsection{Simulation Run 3}

The larger plasma temperature leads to a larger thermal pressure jump between the dense and upstream plasma even if the density step is smaller. The larger $\beta_e$ furthermore implies that magnetic field effects are weaker. The increased electron temperature allows for larger electron drift speeds before cold beam instabilities set in.

\begin{figure}
\includegraphics[width=\columnwidth]{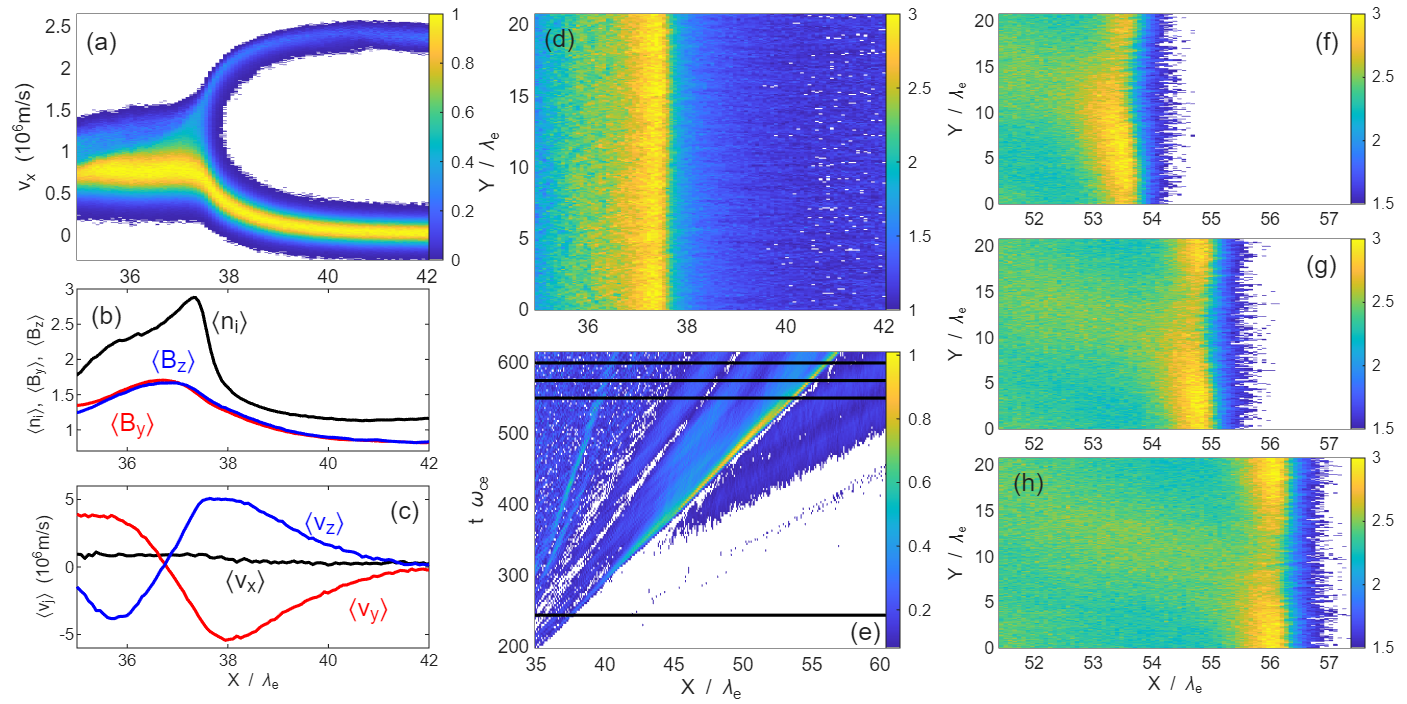}
\caption{The proton phase space density distribution $f_i(x,v_x)$ at $t\omega_{ce}=244.7$, which is normalized to the peak density value far upstream, is shown on a linear color scale in~(a).~(b) shows the y-averages of the proton density $\langle n_i \rangle$ (in $n_0$) and the magnetic field components $\langle B_y \rangle$ and $\langle B_z \rangle$ (in $B_0$) at the same time. The y-averaged mean electron velocities $\langle v_x \rangle$ , $\langle v_y \rangle$, and $\langle v_z \rangle$ are shown in~(c) also at the time $t\omega_{ce}=244.7$.~(d) shows the proton density in units of $n_0$ at $t\omega_{ce}=244.7$.~(e) shows the time-evolution of the proton density's Fourier spectrum at $k_y\lambda_e=20.8$ on a linear scale with values below 0.1 set to white. The horizontal lines show $t\omega_{ce}=$ 244.7, 551, 576, and 601. Panels~(f-h) show the proton densities at the times $t\omega_{ce}=$ 551, 576, and 601. Density values below 1.5$n_0$ are set to white.}
\label{fig7}
\end{figure}

Figure~\ref{fig7} shows the shock at selected times. 
Figure~\ref{fig7}(a) shows the phase space density distribution of the protons at the time $t\omega_{ce}=244.7$ and Fig.~\ref{fig7}(d) shows their spatial density distribution. At this time, the shock is planar and reflects some of the upstream protons resulting in a shock-reflected proton beam with a density $\approx 0.1 n_0$. The shock has fully formed at $t\omega_{ci}=0.133 \ll 2\pi$. Supercritical shocks form on ion gyroscales and the shock in our simulation is thus clearly a subcritical one. 

Figure~\ref{fig7}(b) shows a density overshoot that forms a cusp at $x\approx 37.5 \lambda_e$. Its peak density is larger than that of the shocks in Run 1 and 2. The perpendicular magnetic field components are also compressed to larger values but they do not form a cusp. Here, the density overshoot is no longer following the magnetic overshoot. 

Figure~\ref{fig7}(c) shows electron drift velocities along y and z that exceed those seen before by the factor 2.5. The modulus of the drift velocity reaches an Alfv\'enic Mach number 12.5, which exceeds the shock speed by the factor 9. 

Figure~\ref{fig2}(b) showed that such large drift speeds lead to an exponential growth rate of the hybrid mode with $k_y\lambda_e =0.3$ of about $8\times 10^{-3}\omega_{ce}$. The electrons drift in a magnetic field with a magnitude $\approx 2B_0$ and density $\approx 2.5n_0$, which should increase the growth rate compared to that of an instability in the far upstream plasma. 

We can study the growth of the hybrid mode with $k_y\lambda_e = 0.3$ by examining the Fourier spectrum of the proton density. The proton density in each time slice computed by the simulation is Fourier transformed over $y$ for all $x$. The fundamental Fourier mode corresponding to $k_y\lambda_e = 0.3$ of all time slices form its time series.

Figure~\ref{fig7}(e) shows the result. A signal with a growing amplitude is observed, which travels at the shock speed to increasing $x$. The signal is at noise levels at the time $t\omega_{ce}=244.7$ when the shock in Fig.~\ref{fig7}(d) was planar. Figures~\ref{fig7}(f-h) show the proton density distributions at the late times marked in Fig.~\ref{fig7}(e). A density wave is travelling in the direction of decreasing $y$ in the shock's overshoot covering about $5\lambda_e$ during the time interval $\Delta_t \omega_{ce} =50$. Its speed is thus around $2.4\times 10^6$m/s or $7c_s$. The hybrid wave drifts in the same y-direction as the electrons (see Fig.~\ref{fig7}(d)) but at lower speed. The hybrid wave speed exceeds by far that of an ion-acoustic wave and even the shock thereby evidencing its hybrid nature. It propagates in a channel that is equally wide as the density overshoot in Fig.~\ref{fig7}(d) where the plasma is approximately uniform. 

\begin{figure}
\includegraphics[width=\columnwidth]{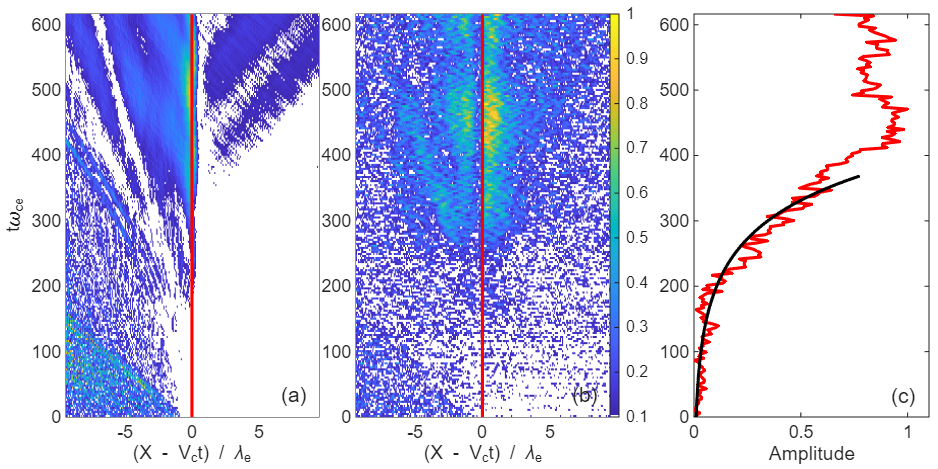}
\caption{The Fourier spectra of the proton density and the $B_y$ component, which were transformed into the reference frame moving with the speed $v_c$ of the shock's density overshoot, are displayed by panels~(a) and~(b), respectively. Both are normalized to their peak values and displayed on the linear color scale. The color bar of~(b) applies to both panels.~(c) shows the amplitude spectrum at $(x-v_ct)=0$. The black curve is an exponential fit with the growth rate $0.012\omega_{ce}$.}
\label{fig8}
\end{figure}

A Galilei-transform into the frame moving with the speed $v_c$ of the density overshoot is applied to the Fourier spectrum in Fig.~\ref{fig7}(e) and its equivalent for the $B_y$ component. The proton density spectrum is shown in Fig.~\ref{fig8}(a) and the magnetic field spectrum in Fig.~\ref{fig8}(b).
The density oscillation grows at the exponential rate $0.012\omega_{ce}$, which is 50\% higher than that in Fig.~\ref{fig2}(b) and probably caused by the larger local density and magnetic field values. 

The exponential growth phase stops at $t\omega_{ce}\approx 400$ giving rise to a wave with constant amplitude. Figure~\ref{fig8}(b) shows that the propagating hybrid wave perturbs the magnetic field around it causing density waves that propagate away from $x=v_ct$ in Fig.~\ref{fig8}(a). The magnetic field direction is oblique to their wave vector and the escaping waves are probably oblique whistler waves.

\subsection{Simulation Runs 4-6}

The thermal pressure jump driving the outflow in Runs 4-6 is higher than in Run~3. The initial conditions are identical but the statistical resolution of the plasma varies. Run 4, which is labeled L, uses 36 CPs per cell per species. Run 5 (M) doubles the number of CPs. Run 6 (H) uses twice as many CPs as Run 5. 

\begin{figure}
\includegraphics[width=\columnwidth]{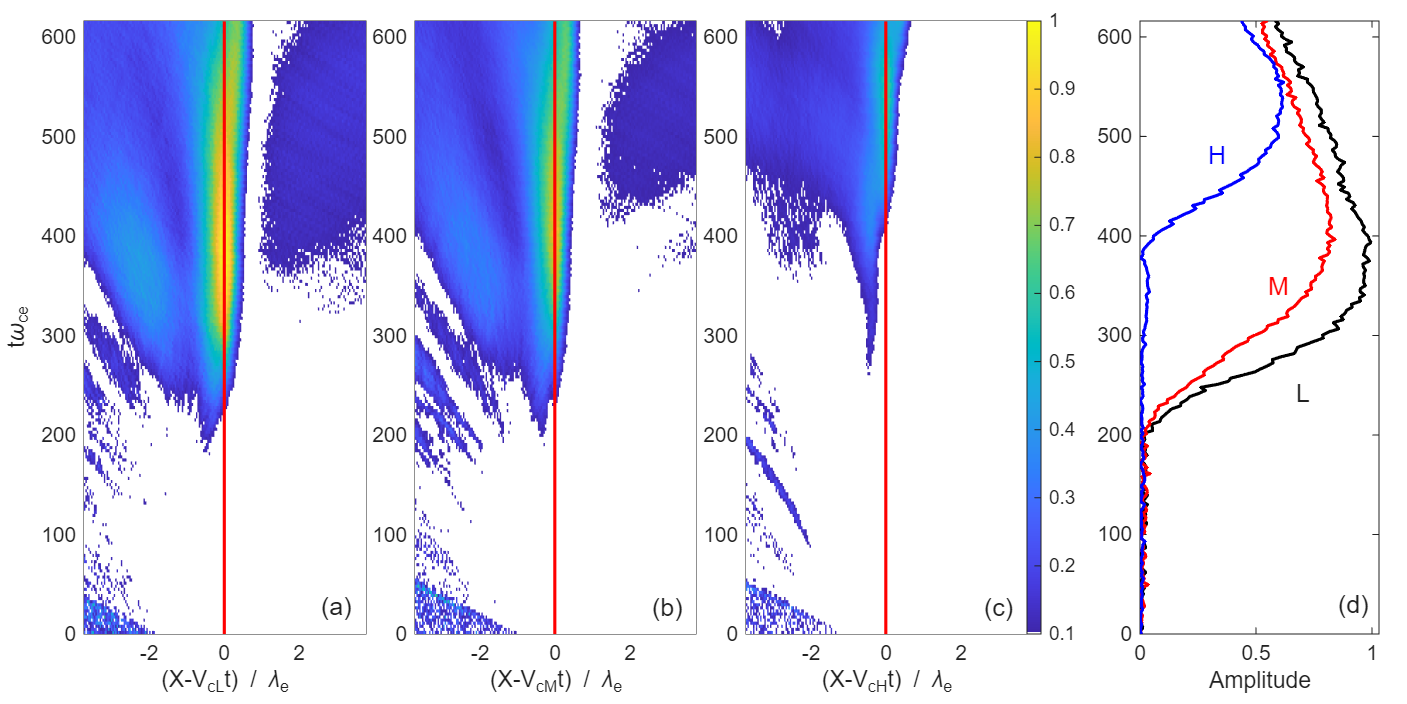}
\caption{(a-c) show the Fourier spectra of the proton density mode with $k_y\lambda_e=0.3$ in simulation Run 4~(Panel a), Run 5~(Panel b), and Run 6~(Panel c) in the shock frame. The spectra are normalized to the peak value of ~(a) and displayed on a linear color scale where values below 0.1 are set to white. The Galilei transforms for the three Runs use $v_{cL}=2.008$, $v_{cM}=1.955$, $v_{cH}=1.866$. The vertical red lines mark zero. Panel~(d) shows the Fourier amplitudes along the red lines in~(a-c).}
\label{fig9}
\end{figure}

Figure~\ref{fig9} shows the Fourier spectra of the proton density. 
A small systematic change of the shock speed with the number of CPs is observed. The shock in Run 5 is 3\% slower than in Run 4. The shock in Run 6 is 4\% slower than that in Run 5. A larger number of CPs leads to less electric field noise and, thus, less electron diffusion. It is possible that larger noise levels facilitate the transport of electrons through the magnetic ramp. Their decreased resistance may speed up the shock.

Comparing Figs.~\ref{fig9}(a-c) shows that the growth of the hybrid waves is delayed with an increasing number of CPs per cell, which can be explained with a decreasing amplitude of the noise that provides the seed waves. The amplitudes at the central x-position of the hybrid waves, which are shown in Fig.~\ref{fig9}(d), do not seem to grow exponentially. 

The waves give rise to large density oscillations that expand in the downstream direction. A plasma density, which varies along the shock boundary, causes a nonuniform compression of the protons that cross it. The proton density downstream of the shock gets modulated by the nonuniform compression. 

Waves propagating upstream are visible in Figs.~\ref{fig9}(a,~b) but not in Fig.~\ref{fig9}(c), where the amplitude is below the cut-off value of the color bar. Their wave vector points obliquely to $\mathbf{B}_0$ and the waves can be oblique whistler waves.

\section{Discussion}

We have addressed wave growth in the transition layer of a subcritical perpendicular fast magnetosonic shock in collisionless plasma. We solved the linear dispersion relation for waves in plasma consisting of unmagnetized ions propagating through kinetic magnetized electrons~\cite{Muschietti}. Only one ion population was considered, which is representative for a drift instability like that discussed in~\cite{Drift3}.
We picked the special case of an ion beam drifting perpendicularly across the magnetic field and waves propagating in the plane spanned by the ion velocity and magnetic field direction. We considered waves propagating at the angle $45^\circ$ relative to the magnetic field $\mathbf{B}_0$ with wavelengths between the ion skin depth $\lambda_i$ and the electron skin depth $\lambda_e$. We considered drift speeds of the ion beam higher than the Alfv\'en speed $v_A$ up to a value $12.5v_A$. Wave coupling between the oblique whistler and the ion-acoustic wave led to unstable hybrid waves. 

We compared the analytic growth rates to those obtained from waves growing in 1D PIC simulations and found that they agree reasonably well. Based on the results from the analysis of the linear dispersion relation here and in ~\cite{Drift3,Muschietti}, we concluded that fast wave growth can be accomplished in plasma with a plasma $\beta$ close to unity where drift speeds can reach a high Alfv\'enic Mach number while remaining below an electron thermal speed; the latter suppresses cold-beam instabilities leaving the hybrid wave instability as the dominant one. 

We performed two 2D PIC simulations in a low $\beta$ plasma considering two ion species with different masses. Subcritical perpendicular shocks formed and propagated at the speed $1.35v_{fms}$. A fast magnetosonic Mach number 1.35 is well below the one where such shocks become subcritical. The drift speed of electrons relative to ions in the shock transition layer was not much larger than the shock speed. The low Alfv\'enic Mach number implied a low growth rate of hybrid waves. Any hybrid waves growing in the transition layer would be transported downstream before they could reach a significant amplitude. We could not observe any hybrid wave growth in the shock transition layer.

Simulation Run 3 used a hotter plasma giving the electrons a thermal-to-magnetic pressure ratio $\beta_e =0.6$. The perpendicular shock expanded at the fast magnetosonic Mach number 1.91 just below the value of 2 where such shocks can become non-stationary and supercritical. In plasma, where only the electrons are magnetized, the electron drift across $\mathbf{B}_0$ is sustained by the $\mathbf{E}\times \mathbf{B}$ drift. The ambipolar electric field, also known as the thermoelectric field, and the Hall electric field are responsible for the electric field $\mathbf{E}$ field. The drift speed of the electrons exceeded $v_A$ and the shock speed by an order of magnitude. 

A hybrid wave grew in the density overshoot in the shock transition layer and propagated along it at a speed much higher than the ion-acoustic speed $c_s$. Its wave length and exponential growth rate were close to the values obtained from the solution of the linear dispersion relation. The hybrid wave propagated along a narrow channel where the plasma density and magnetic field were uniform. We can thus understand this instability as an MTSI. The wave propagation angle $45^\circ$ relative to $\mathbf{B}_0$ gave the hybrid wave a magnetic component, which gave rise to waves propagating away from the shock transition layer.

Hybrid waves grew also in the density overshoot of the subcritical perpendicular shocks in simulation Runs~4-6. However, the wave growth was no longer purely exponential. This does not rule out the MTSI and the drift instability as the causes. The non-exponential wave growth could be caused by a plasma distribution in the shock transition layer that is not uniform in space and time. We leave the identification of the cause of the non-exponential growth to future work.

We can draw two important key conclusions from the simulation results. Firstly, subcritical perpendicular shocks in collisionless plasma can be rippled. Secondly, the ripples are caused by a linear instability that is similar to the MTSI and the oblique electromagnetic drift instability. Based on our findings, we may speculate on the cause of rippes on shock boundaries observed by the MMS satellites.

The low-Mach number quasi-perpendicular shocks observed in~\cite{Hanson} were not rippled. Based on our simulation results, we may argue that the absence of ripples is not tied to their subcritical nature. It is, however, possible that the MTSI is less effective in plasma conditions that differ from those we considered here. The ability of the MTSI may also decrease at shocks where the curvature is not negligible. 

Our simulations suggest that the MTSI can grow in $\beta_e \sim 1$ plasma. The stronger electron heating by supercritical shocks leads to a larger $\beta_e$, which may boost the MTSI and cause stronger ripples at supercritical shocks. If we assume that the MTSI can drive waves in the transition layers of supercritical shocks, we can compare the waves to those observed at the supercritical quasi-perpendicular bow shock~\cite{BowShock1}. 

The waves observed by the MMS mission were Alfv\'en waves propagating approximately along the magnetic field at a speed close to the local Alfv\'en speed. Their wavelength was 175 km, which is about 2.3 $\lambda_i$ in the solar wind plasma. Only waves propagating parallel to the magnetic field were observed.

The MTSI drives waves that propagate at practically all angles relative to $\mathbf{B}_0$. Their growth rate does not vary much with the angle $\theta$ between the wavevector $\mathbf{k}$ and $\mathbf{B}_0$. However, the growth rate varies strongly with the wavenumber. The hybrid wave we observed here had a wavelength of 20.8$\lambda_e$ or $\lambda_i/2$, which is about 20\% of the wavelength observed by the MMS satellites. The wavelength $\lambda_i/2$ corresponds to 35 km in plasma with a number density $10~\mathrm{cm}^{-3}$. 

The spatial separation between the MMS satellites in~\cite{BowShock1} was 25 km. They can unambigously identify waves with wavelengths that are at least twice that value. A wave with the wavelength 35 km could not be resolved properly. The wavelength of the waves driven by the MTSI increases with a decreasing angle $\theta$. Waves with a wavelength $2.3\lambda_i \gg $ 25 km only grow for a $\theta \approx 0$. It is thus possible that the low-pass filtering excluded all hybrid waves except the one observed in~\cite{BowShock1}. 

The magnetic field in our simulation pointed along $(0, 1, 1)$. The hybrid wave propagated to decreasing $y$ and, thus, antiparallel to $\mathbf{B}_0$. Reversing the wave propagation direction relative to $\mathbf{B}_0$ is accomplished by a reversal of the electron drift velocity vector. Figure~\ref{fig7}(c) shows that the the electron drift velocity on the downstream side of the magnetic ramp would have the correct direction. If the MTSI would cause the ripples at the Earth's supercritical shock, it would have to develop on the downstream side of the shock transition layer. 

The PIC simulation in~\cite{ShockSide} showed that the lower-hybrid drift instability can develop on the downstream side of the shock ramp but not on its upstream side. The lower-hybrid drift instability forms the special case $\theta = 90^\circ$ of the oblique electromagnetic drift instability. In our simulation the hybrid modes, which are twice as fast as the lower-hybrid drift waves in~\cite{ShockSide}, could grow on the side of the ramp facing the upstream direction. This may no longer be possible at supercritical shocks where the upstream flow speeds are larger.

Future work has to examine the MTSI as a mechanism to drive shock ripples on the surface of supercritical shocks taking into account also quasi-perpendicular magnetic field directions, plasma conditions closer to those of the solar wind and a third spatial dimension. At present, this might be prohibitively expensive for PIC simulations. 

Hybrid simulations, which employ a kinetic model for ions and approximate electrons by an inertialess fluid with thermal pressure, may be able capture shock ripples in 3D simulations. At low wave numbers, the Hall mode resolved by hybrid simulations follows closely the whistler mode in PIC simulations. Inertialess electrons cannot provide damping of the Hall mode. The wave properties will diverge at large wavenumbers. The electron thermal pressure term in Hybrid simulations is also not exact, which may modify the properties of the ion-acoustic wave. The ion-acoustic wave mode and the Hall mode can nevertheless couple and form waves, which may behave similarly to the hybrid waves in PIC simulations at low wave numbers. Indeed, waves were observed in the transition layers of fast magnetosonic shocks in PIC and hybrid simulations albeit with different wavelengths and growth rates~\cite{Hellinger}. 

\section*{Acknowledgements} The simulations were performed on resources provided by the National Academic Infrastructure for Supercomputing in Sweden (NAISS) at the National Supercomputer Centre partially funded by the Swedish Research Council through grant agreement no. 2022-06725.

\section*{Data availability statement} All data that support the findings of this study are included within the article (and any supplementary files).

\section*{Conflict of interest} The authors declare that they have no conflict of interest.

\end{document}